\documentclass[prl,twocolumn,floatfix,superscriptaddress,amsmath,citeautoscript,aps,longbibliography]{revtex4-2}
\pdfoutput=1
\usepackage[T1]{fontenc}\usepackage[latin1]{inputenc}
\usepackage{dcolumn,bm,csquotes,graphicx,color,booktabs,microtype,afterpage} \graphicspath{{Figures/}}
\usepackage[charter,greekuppercase=italicized]{mathdesign}
\renewcommand{\figurename}{Fig.}
\renewcommand{\tablename}{Table}
\makeatletter\renewcommand{\fnum@figure}[1]{\figurename~\thefigure.}\makeatother
\makeatletter\renewcommand{\fnum@table}[1]{\tablename~\thetable.}\makeatother
\newcount\hh \newcount\mm
\hh=\time \divide\hh by 60
\mm=\hh \multiply\mm by 60 \mm=-\mm
\advance\mm by \time
\def\now{\number\hh:\ifnum\mm<10{}0\fi\number\mm}
\usepackage[colorlinks,plainpages=false,linkcolor=blue,urlcolor=blue,citecolor=blue,pdfpagemode=UseNone,pdfstartview=FitBH]{hyperref}

\newcommand{\life}{LiFeP$_2$O$_7$}

\usepackage{soul}
\usepackage{orcidlink} 

\begin{document}
\title{Magnetic interactions and spin-flop transition in LiFeP$_2$O$_7$}

\author{N.~D.\ Andriushin\,\orcidlink{0000-0001-5400-8719}}
\email{nikita.andriushin@tu-dresden.de}
\affiliation{Institut f{\"u}r Festk{\"o}rper- und Materialphysik, Technische Universit{\"a}t Dresden, D-01062 Dresden, Germany}

\author{S.~M.\ Avdoshenko\,\orcidlink{0000-0001-5839-3079}}
\affiliation{Leibniz-Institut f{\"u}r Festk{\"o}rper- und Werkstoffforschung, IFW-Dresden, 01069 Dresden, Germany}

\author{J.\ Ollivier\,\orcidlink{0000-0003-2806-8130}}
\affiliation{Institut Laue-Langevin, 71 Avenue des Martyrs, CS 20156, 38042 Grenoble CEDEX 9, France}

\author{Y.~Kuk\,\orcidlink{0000-0002-7884-5965}}
\author{P.\ S. Halasyamani\,\orcidlink{0000-0003-1787-1040}}
\affiliation{Department of Chemistry, University of Houston, Houston, TX 77204-5003, USA}

\author{D.~C.\ Peets\,\orcidlink{0000-0002-5456-574X}}
\affiliation{Institut f{\"u}r Festk{\"o}rper- und Materialphysik, Technische Universit{\"a}t Dresden, D-01062 Dresden, Germany}

\author{D.~S.\ Inosov\,\orcidlink{0000-0003-0639-2503}}
\email{dmytro.inosov@tu-dresden.de}
\affiliation{Institut f{\"u}r Festk{\"o}rper- und Materialphysik, Technische Universit{\"a}t Dresden, D-01062 Dresden, Germany}
\affiliation{W\"urzburg-Dresden Cluster of Excellence on Complexity and Topology in Quantum Matter\,---\,\textit{ct.qmat}, TU Dresden}

\begin{abstract}\noindent
The diphosphate LiFeP$_2$O$_7$, which has potential Li-ion battery applications and is a known multiferroic, has recently been proposed as a candidate altermagnet. Below $T_\mathrm{N} = 27$~K, the Fe$^{3+}$ moments form an almost collinear antiferromagnetic structure with propagation vector $\mathbf{k} = 0$. Using inelastic neutron scattering, we measure the magnon spectrum and describe it with linear spin-wave theory, using five antiferromagnetic Heisenberg exchange interactions and the dipole--dipole interaction. The same model accounts for the orientation of the ordered moments and, semi-quantitatively, for the spin gap and the spin-flop transition, which we confirm by magnetization measurements and spin-dynamics simulations. A key observation is the lifted degeneracy of the two magnon branches: although the splitting lies below the instrumental resolution, it is revealed by a systematic modulation of the magnon peak energies. The model reproduces this splitting and attributes it to the dipole--dipole interaction. No magnon splitting related to altermagnetic exchange is observed within our resolution.
\end{abstract}

\maketitle

\life\ has been investigated in numerous studies~\cite{Riou_1990, V_ti__2000, Rousse_2002, SALAH_2005, Bih_2009, Zhang_2012, Apostolov_2021}, which have established it as a compound of interest from several perspectives, including its rich chemistry, relevant to rechargeable lithium batteries~\cite{Wurm_2002}, and its multiferroic properties~\cite{PhysRevB.86.094414}. \life\ crystallizes in the polar monoclinic space group $P2_1$, with Fe$^{3+}$O$_6$ octahedra linked through elongated PO$_4$ tetrahedra~\cite{PhysRevB.86.094414}. Neutron diffraction shows that the magnetic moments, which order below $T_\mathrm{N} = 27$~K, form an almost collinear antiferromagnetic structure with propagation vector $\mathbf{k} = 0$~\cite{Rousse_2002}. The moments point predominantly along the $a$ axis; the deviation from perfect collinearity is a small canting along $b$, with a ferromagnetic component estimated at $0.024\,\mu_\mathrm{B}$ per Fe$^{3+}$ ion, while the paramagnetic effective moment is $\sim\!6\,\mu_\mathrm{B}$ per Fe$^{3+}$ ion~\cite{PhysRevB.86.094414}.

Recent theoretical studies have proposed \life\ as a collinear altermagnet candidate~\cite{Guo_2023, Bai_2024}, which motivates a closer look at its magnetic properties. Here we report a significant effective anisotropy in \life\ that drives a spin-flop transition. We measured the spin-wave spectrum by inelastic neutron scattering and reproduce it with high accuracy by linear spin-wave theory (LSWT), which allows us to map the magnetic interactions onto Heisenberg exchanges supplemented by dipole--dipole interactions.

\textit{Inelastic neutron scattering.}---
Large single crystals of \life\ were grown by top-seeded solution growth, as described in detail elsewhere~\cite{Zhang_2012}. For the inelastic neutron scattering (INS) measurements, five single crystals with a total mass of several grams were coaligned. The experiment was performed at a base temperature of 1.5~K on the cold-neutron time-of-flight spectrometer IN5 at the Institut Laue-Langevin (ILL), Grenoble, France~\cite{Ollivier2011}, with an incident wavelength of 3.6~\AA. The sample was oriented with the $(0KL)$ plane horizontal, and the out-of-plane coverage extended to $H = \pm 0.4$~r.l.u.

\begin{figure*}[t]
  \includegraphics[width=\textwidth]{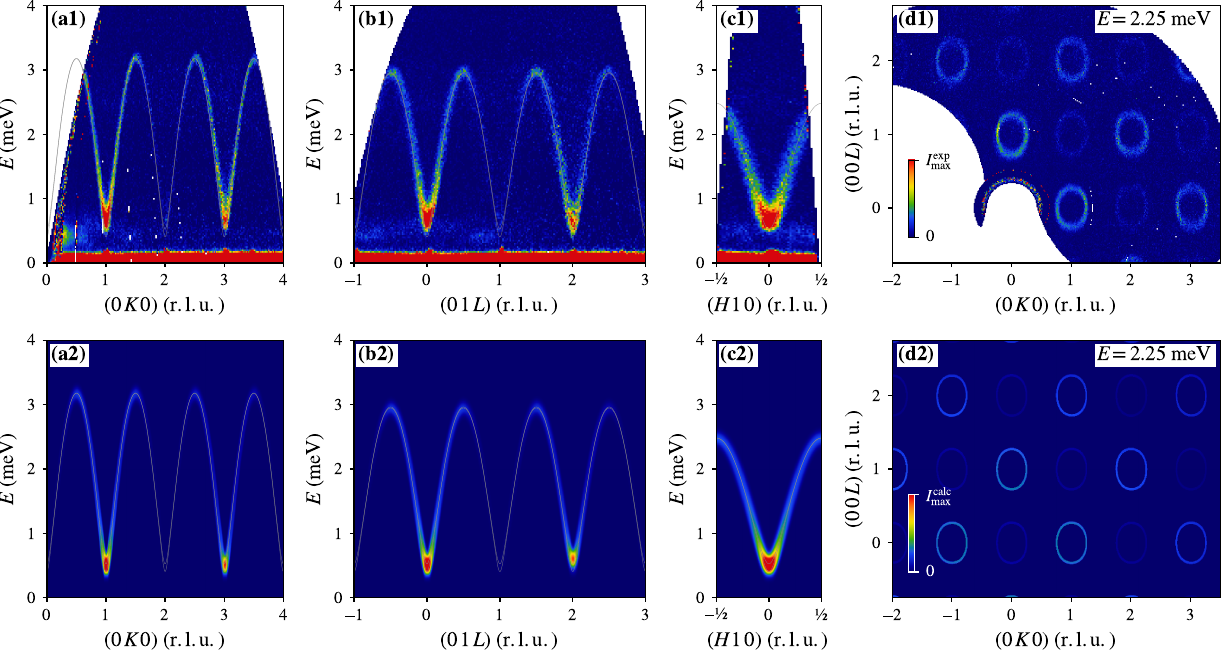}
	\caption{~(a1--c1)~INS energy-momentum cuts along high-symmetry reciprocal-space directions. (d1)~Constant-energy cut integrated over $E = 2.25~\pm0.1$~meV in the ($0KL$) scattering plane. (a2--d2)~The dynamical structure-factor maps obtained through LSWT calculations corresponding to panels (a1-d1). Calculated data simulate integration along the orthogonal reciprocal directions analogous to the experiment. The thin solid curve on top of the color maps is the calculated spin-wave dispersion.}
	\label{Fig1}
\end{figure*}

The data, collected over a wide angular range, reveal an almost conventional antiferromagnetic dispersion [Fig.~\ref{Fig1}(a1--d1)]. The bandwidth is approximately 3~meV, and a clearly resolved spin gap of $\Delta \approx 0.5$~meV, determined from the onset of the magnetic scattering, indicates significant anisotropy. The excitations are resolution limited, with no sign of intrinsic broadening. The magnetic subsystem is three-dimensional: the magnon band disperses along all three directions $H$, $K$, and $L$, with energy scales and steepnesses that differ among the crystallographic directions, reflecting the low symmetry of the crystal structure.

\begin{figure*}[t]
  \includegraphics[width=\textwidth]{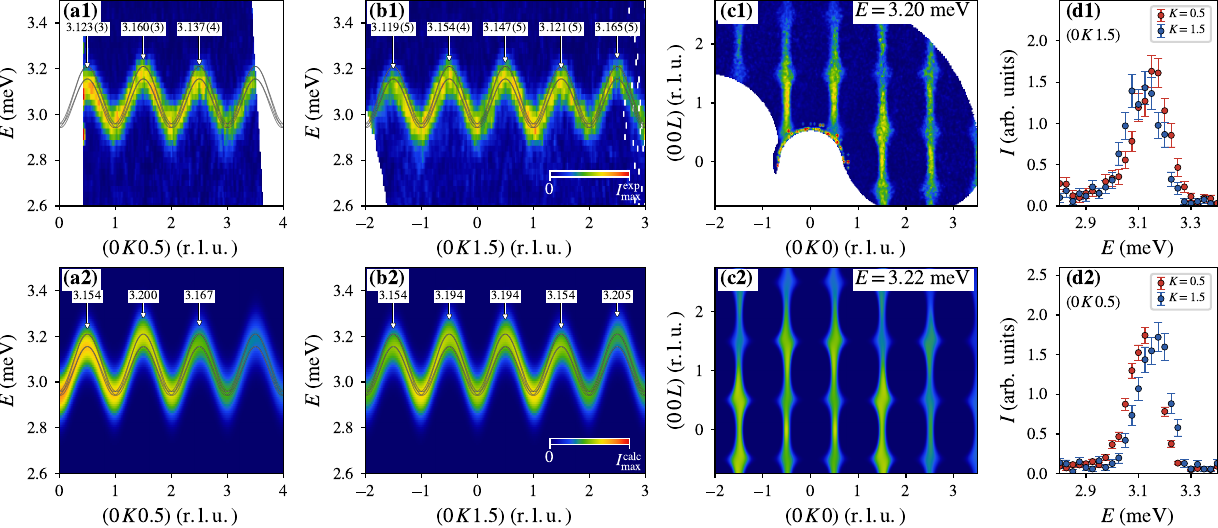}
    \caption{~(a1,b1)~INS energy--momentum cuts along $(0\,K\,0.5)$ and $(0\,K\,1.5)$, respectively, measured at $T = 1.5$~K. The annotations give the peak centers at the dispersion maxima (half-integer $K$), obtained from Gaussian fits of the energy profiles. (c1)~Constant-energy map in the $(0KL)$ scattering plane, integrated over $E = 3.20 \pm 0.05$~meV. (a2--c2)~Dynamical structure factor calculated within LSWT for the panels (a1--c1), integrated along the orthogonal reciprocal directions as in the experiment; the map in (c2) is integrated over $E = 3.22 \pm 0.05$~meV. The annotations in (a2,b2) give the calculated peak positions. Thin solid curves in (a1--b2) show the calculated spin-wave dispersion for both domains related by time-reversal symmetry. (d1,d2)~Energy cuts at $K = 0.5$ and $1.5$ for (d1) $L = 1.5$ and (d2) $L = 0.5$, i.e. at the maxima in panels (b1) and (a1).}
	\label{Fig2}
\end{figure*}

With two Fe$^{3+}$ ions per unit cell and $\mathbf{k} = 0$ order, the spectrum consists of two magnon branches, which appear as a single band within our resolution. Their splitting nevertheless becomes visible because the spectral weights of the two branches vary with the scattering vector, so that the observed peak is pulled towards the stronger branch. Cuts along $K$ at half-integer $L$ show a slightly modulated dispersion: the peaks at $(0\,\pm\!\frac{1}{2}\,\frac{3}{2})$, $(0\,\frac{5}{2}\,\frac{3}{2})$, and $(0\,\frac{3}{2}\,\frac{1}{2})$ lie consistently $\sim\!30~\mu$eV higher than those at $(0\,\pm\!\frac{3}{2}\,\frac{3}{2})$, $(0\,\frac{1}{2}\,\frac{1}{2})$, and $(0\,\frac{5}{2}\,\frac{1}{2})$. These pairs of points differ by a reciprocal-lattice vector, so two degenerate branches would give identical peak energies. Therefore the observed shift requires two non-degenerate branches. Where the peak lies higher, the upper branch carries more spectral weight, whereas at the counterpart points the lower branch dominates. The shift becomes more pronounced as the splitting increases or the resolution improves. The modulation is also visible in the constant-energy map at $E = 3.20 \pm 0.05$~meV [Fig.~\ref{Fig2}(c1)]: this cut integrates over the tops of the upper peaks, while the lower ones fall mostly outside the integration range, producing a modulated intensity pattern. The pattern does not arise from an overall change in intensity, since the total magnon intensity is nearly constant over the region of reciprocal space shown [Fig.~\ref{Fig2}(a1,b1)]. The peak shift can also be seen on energy cuts at positions of dispersion maxima [Fig.~\ref{Fig2}(d1,d2)]. 

\textit{Linear spin-wave theory.}---
The INS data reveal a gapped magnon spectrum with a finite band splitting. To understand the origin of these observations, we performed LSWT simulations with the \textsc{Sunny} package~\cite{Zhang_2021,Dahlbom2025}, treating the Fe$^{3+}$ moments as classical dipoles (dipole mode).

\begin{figure}
  \includegraphics[width=0.8\columnwidth]{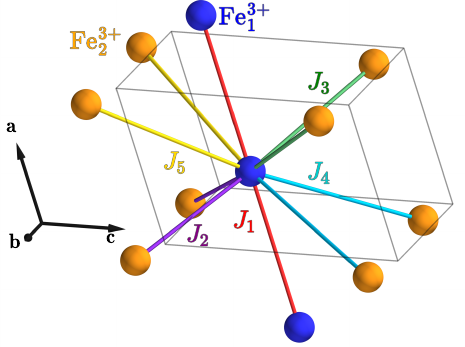}
	\caption{~Structural unit cell with only Fe$^{3+}$ ions shown (blue Fe$_1^{3+}$ and orange Fe$_2^{3+}$ are two magnetic sublattices), showing the Fe-Fe exchange paths $J_1$--$J_5$.}
	\label{Fig3}
\end{figure}

The monoclinic crystal structure of \life\ gives rise to several inequivalent exchange bonds, each coupling a given Fe site to a pair of neighboring sites. We consider interactions up to the fifth-nearest neighbor, $J_1$--$J_5$, following the classification of Ref.~\cite{Whangbo_2004} (see Fig.~\ref{Fig3}). Only $J_1$ couples moments within the same sublattice, whereas $J_2$--$J_5$ couple Fe ions belonging to different sublattices. In all cases the exchange path involves two oxygen ions, and spin-dimer analysis predicts all five super-superexchange interactions to be antiferromagnetic~\cite{Whangbo_2004}.

The sizable spin gap requires a source of magnetic anisotropy. Since Fe$^{3+}$ has no orbital moment $L = 0$, single-ion anisotropy arises only in high orders of spin--orbit coupling and is expected to be weak, even for the moderately distorted FeO$_6$ octahedra in \life. On the other hand, the exchange interactions in \life\ are comparatively weak, as reflected by the relatively low $T_\mathrm{N} = 27$~K and the absence of direct superexchange paths, while the Fe$^{3+}$ moment is large. The dipole--dipole interaction is therefore a natural source of anisotropy. The exchange interactions are taken to be purely isotropic (Heisenberg type), and the spin Hamiltonian reads
\begin{equation}
\mathcal{H} = \sum_{\langle ij \rangle} J_{ij}\, \mathbf{S}_i \cdot \mathbf{S}_j + \mathcal{H}_\mathrm{dip},
\end{equation}
with $S = \frac52$, where $\mathcal{H}_\mathrm{dip}$ is the long-range dipole--dipole interaction between the moments $g\mu_\mathrm{B}\mathbf{S}_i$, evaluated by Ewald summation.

Although the model contains several parameters, it is essentially minimal. Because of the monoclinic symmetry, at least three exchange couplings are required to reproduce the dispersion along each of the $H$, $K$, and $L$ directions. However, an antiferromagnetic $J_1$--$J_2$--$J_3$ model does not stabilize the observed $\mathbf{k} = 0$ order and instead strongly favors a state with $\mathbf{k} = (\frac12\,0\,\frac12)$ (see Section~S1 of the Supplemental Material~\cite{SI}). It is therefore necessary to include $J_4$ and $J_5$, whose Fe--Fe distances (6.28 and 6.31~\AA, respectively) are only slightly longer than those of $J_1$--$J_3$ (4.81--5.52~\AA).

The dipole--dipole interaction distinguishes between the two magnetic domains related by time-reversal symmetry. As a result, within a single domain the excitations at $\mathbf{Q}$ and $-\mathbf{Q}$ can differ, while the excitations of one domain at $\mathbf{Q}$ coincide with those of the other domain at $-\mathbf{Q}$. Since the measured spectra show no such asymmetry, we assume equal domain populations and average over both domains in the simulations. The dispersion curves of both domains are shown as solid lines in Figs.~\ref{Fig1} and \ref{Fig2}.

The exchange parameters were fitted to the INS data along the high-symmetry paths $(0\,K\,0)$, $(0\,1\,L)$, and $(H\,1\,0)$, as well as along the lower-symmetry paths $(0\,K\,\frac{1}{2})$, $(0\,K\,\frac{3}{2})$, $(H\,0\,\frac{3}{2})$, $(H\,0\,\frac{3}{4})$, and $(0.3\,\frac{1}{4}\,L)$. The fit yields a well-defined solution in which $J_3$ and $J_4$ are the strongest exchange interactions. The resulting parameters are summarized in Table~\ref{tab:params}, and further details on the fit quality are given in Section~S2 of the Supplemental Material~\cite{SI}. The simulated spectra in Figs.~\ref{Fig1}(a2--d2) and \ref{Fig2}(a2--c2) can be compared directly with the experimental data in Figs.~\ref{Fig1}(a1--d1) and \ref{Fig2}(a1--c1), respectively.

The dipole--dipole interaction alone accounts for most of the anisotropic features of the spectrum. Energy minimization yields moments oriented predominantly along $a$, in qualitative agreement with neutron diffraction~\cite{Rousse_2002}. The band splitting observed at half-integer $K$ and $L$ has dipole--dipole interaction as the origin. Because $\mathcal{H}_\mathrm{dip}$ involves coupling of two sublattices to each other it leads to mixing of the chiral modes rendering the splitting as achiral and not related to altermagnetism. The spin gap is reproduced well but with a minor remaining discrepancy which is discussed below.

\begin{table}[b]
\caption{~Fitted exchange parameters. The bond distances are given in \AA, and the exchange values and their $\pm 2\sigma$ bounds (95.4\% confidence) are given in meV.}
\label{tab:params}
\begin{ruledtabular}
\begin{tabular}{lcccc}
Label & $d$ (\AA)~\cite{Rousse_2002} & $-2\sigma$ & Value & $+2\sigma$ \\
\hline
$J_1$ & 4.809 & 0.005 & 0.062 & 0.005 \\
$J_2$ & 5.163 & 0.010 & 0.030 & 0.011 \\
$J_3$ & 5.522 & 0.020 & 0.220 & 0.016 \\
$J_4$ & 6.280 & 0.015 & 0.214 & 0.020 \\
$J_5$ & 6.311 & 0.012 & 0.166 & 0.011 \\
\end{tabular}
\end{ruledtabular}
\end{table}

\begin{figure}
  \includegraphics[width=\columnwidth]{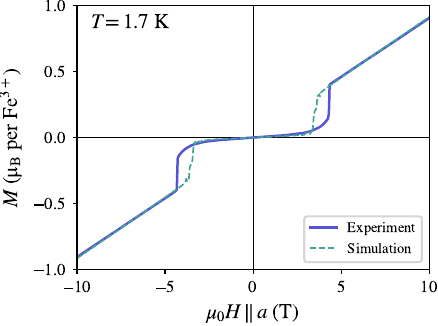}
	\caption{~Magnetization data at 1.7~K (after cooling in zero field) for field along the $a$ direction showing a spin-flop transition at $\mu_0 H_\mathrm{SF} = 4.3$~T. The dashed line shows the simulation obtained with Landau-Lifshitz dynamics.}
	\label{Fig4}
\end{figure}

\textit{Spin-flop transition.}---
A dc magnetization measurement was performed using the vibrating-sample magnetometer (VSM) option of a Cryogenic Ltd.\ Cryogen-Free Measurement System (CFMS). The single-crystalline sample was aligned with an x-ray Laue diffractometer and fixed to a plastic rod sample holder with GE varnish, with the field applied along $a$, close to the direction of the ordered moments in zero field. An $M(H)$ loop was measured at the base temperature of 1.7~K after cooling in zero field. The magnetization reveals a spin-flop transition at $\mu_0 H_\mathrm{SF} = 4.3$~T without significant hysteresis (Fig.~\ref{Fig4}), directly related to the spin gap observed by INS.

To compare with the model established from the INS data, we simulated the magnetization curve at finite temperature using the Landau-Lifshitz dynamics approach as implemented in the \textsc{Sunny} package, with the exchange parameters of Table~\ref{tab:params} and the dipole--dipole interaction. The simulations were performed at 1.7~K on a $10 \times 6 \times 10$ supercell (1200 spins), averaging over six independent replicas.

The simulations reproduce the spin-flop transition at $\mu_0 H_\mathrm{SF} \approx 3.5$~T, somewhat below the experimental value. Since the sole source of anisotropy in the model is the dipole--dipole interaction, the predicted transition arises entirely from it.  Dipole--dipole thus accounts for about 80\% of the observed spin-flop field and is evidently the predominant source of anisotropy in \life.  The $\sim\!0.8$~T discrepancy requires an additional anisotropy contribution, which we address in the Discussion.

\textit{Discussion and conclusion.}---The spin-wave spectrum of \life\ is comprehensively described by a model with five Heisenberg exchange interactions and dipole--dipole interactions. This model reproduces both the dispersion and the intensities of the INS data, and it appears to be the minimal model that does so. The fitted interaction parameters have well-defined uncertainties and agree qualitatively with the predictions of the spin-dimer analysis~\cite{Whangbo_2004}.

Despite this level of agreement, some discrepancies remain: the simulated zone-center energies lie $\sim\!0.1$~meV below the observed ones, and the simulated spin-flop field is $\sim\!20\%$ lower than measured. Both point to an additional source of anisotropy. The most obvious candidate would be single-ion anisotropy. It is expected to be small, since Fe$^{3+}$ is a high-spin $3d^5$ ion without orbital moment, but since all other interactions are also relatively weak, it could conceivably play a role. However, complete active space (CAS) calculations for the FeO$_6$ octahedron yield a total zero-field splitting of only $\sim\!4~\mu$eV, with an easy axis close to $b$ rather than $a$ (Section~S4 of the Supplemental Material~\cite{SI}). Single-ion anisotropy is thus negligible and would, if anything, slightly lower the spin gap.

A further potential source of anisotropy is Dzyaloshinskii--Moriya interactions (DMI), which are only allowed if the exchange pathways do not have inversion symmetry.  Since \life\ crystallizes in a relatively low-symmetry $P2_1$ structure, there are no inversion centers, and DMI are allowed on all exchanges. DMI contributions are normally weak but finite, and could contribute. As discussed in Section~S5 of the Supplemental Material~\cite{SI}, DMI can explain the ferromagnetic canting observed in Ref.~\cite{PhysRevB.86.094414}, but its contribution to the spin gap is expected to be far too small to explain the observed discrepancy. Another possibility to enhance the spin gap is anisotropic exchange interactions, which can generally differ from single-ion anisotropy estimated in our DFT calculations. However, reliable verification of a model with anisotropic exchanges would require more constraints from the experimental data as the number of allowed fit parameters increases considerably.

The dipole--dipole interaction has a further consequence. The antiferromagnetic order of \life\ breaks both time-reversal and inversion symmetry, which allows nonreciprocal magnons, i.e., excitations whose energies at $\mathbf{q}$ and $-\mathbf{q}$ differ~\cite{PhysRevB.101.224419, Sato_2019}. In our model, the dipole--dipole interaction indeed produces such a nonreciprocity along $b$, with opposite sign in the two antiferromagnetic domains related by time-reversal symmetry. With equal domain populations, as in our zero-field-cooled sample, the two contributions averaged and the measured spectrum is reciprocal. Because the N\'eel vector is coupled to the weak ferromagnetic moment along $b$, however, a single domain can be selected by cooling in a magnetic field along $b$. This would make the nonreciprocity directly observable by INS, as demonstrated for the DMI-driven case in $\alpha$-Cu$_2$V$_2$O$_7$~\cite{PhysRevLett.119.047201}. Hence \life\ offers a bulk antiferromagnet in which it is intrinsic and switchable by domain selection.

Finally, we turn to the question of altermagnetism. As mentioned above, \life\ has been proposed as a candidate collinear altermagnet~\cite{Guo_2023,Bai_2024}, since the two Fe$^{3+}$ sublattices are related only by a $2_1 \parallel [010]$ screw axis, and not by a translation or an inversion. The shortest-range exchange that could produce an altermagnetic splitting is $J_{11}$, with an Fe--Fe distance of 9.38~\AA. As shown in Section~S3 of the Supplemental Material~\cite{SI}, no chiral magnon splitting is observed at the wave vectors where it would be largest, nor any additional broadening that would indicate its presence. Our DFT calculations show an altermagnetic spin splitting of the electronic bands of $\sim\!10$~meV on average for the topmost valence band along the generic E--$\Gamma$--E path (Fig.~S6 of the Supplemental Material~\cite{SI}), small compared with the electronic bandwidths. \life\ appears to be similar to FeF$_2$, another altermagnet in which the dipole--dipole interaction dominates the magnon splitting: there, the dipolar splitting is of the order of 0.1~meV, while the altermagnetic splitting was estimated to be only $\sim\!35~\mu$eV~\cite{g6dt-rf8c}. An altermagnetic splitting of comparable or smaller size in \life\ would lie below the resolution of the present data.

\bibliography{bibliography}

@Article{Whangbo_2004,
  author    = {Whangbo, Myung-Hwan and Dai, Dadi and Koo, Hyun-Joo},
  journal   = {Dalton Trans.},
  title     = {Spin dimer and classical spin analyses of the ordered magnetic structures of alkali iron pyrophosphates {NaFeP$_2$O$_7$} and {LiFeP$_2$O$_7$}},
  year      = {2004},
  issn      = {1477-9234},
  issue     = {19},
  pages     = {3019},
  doi       = {10.1039/b401312n},
  publisher = {Royal Society of Chemistry (RSC)},
}

@Article{Riou_1990,
  author    = {Riou, D. and Nguyen, N. and Benloucif, R. and Raveau, B.},
  journal   = {Mater. Res. Bull.},
  title     = {{LiFeP$_2$O$_7$}: {Structure and magnetic properties}},
  year      = {1990},
  issn      = {0025-5408},
  month     = Nov,
  number    = {11},
  pages     = {1363--1369},
  volume    = {25},
  doi       = {10.1016/0025-5408(90)90218-Q},
  publisher = {Elsevier BV},
}

@article{PhysRevB.86.094414,
  title = {Weak ferromagnetism and internal magnetoelectric effect in {LiFeP}$_{2}${O}$_{7}$},
  author = {Liang, K.-C. and Zhang, W. and Lorenz, B. and Sun, Y. Y. and Halasyamani, P. S. and Chu, C. W.},
  journal = {Phys. Rev. B},
  volume = {86},
  issue = {9},
  pages = {094414},
  numpages = {7},
  year = {2012},
  month = {Sep},
  publisher = {American Physical Society},
  doi = {10.1103/PhysRevB.86.094414},
  url = {https://link.aps.org/doi/10.1103/PhysRevB.86.094414}
}

@Article{Rousse_2002,
  author    = {Rousse, Gwenaëlle and Rodr\'iguez-Carvajal, Juan and Wurm, Calin and Masquelier, Christian},
  journal   = {Solid State Sci.},
  title     = {A neutron diffraction study of the antiferromagnetic diphosphate {LiFeP$_2$O$_7$}},
  year      = {2002},
  issn      = {1293-2558},
  month     = "June",
  number    = {7},
  pages     = {973--978},
  volume    = {4},
  doi       = {10.1016/S1293-2558(02)01347-X},
  publisher = {Elsevier BV},
}

@Article{V_ti__2000,
  author    = {V{\={\i}}ti{\c{n}}{\v{s}}, {\c{G}}irts and Ka{\c{n}}epe, Zaiga and V{\={\i}}ti{\c{n}}{\v{s}}, Aigars and Ronis, J{\={a}}nis and Dind{\={u}}ne, Antonija and L{\={u}}sis, Andrejs},
  journal   = {J. Solid State Electrochem.},
  title     = {Structural and conductivity studies in {LiFeP$_2$O$_7$}, {LiScP$_2$O$_7$}, and {NaScP$_2$O$_7$}},
  year      = {2000},
  issn      = {1433-0768},
  month     = Feb,
  number    = {3},
  pages     = {146--152},
  volume    = {4},
  doi       = {10.1007/s100080050012},
  publisher = {Springer Science and Business Media LLC},
}

@Article{Zhang_2012,
  author    = {Zhang, Weiguo and Halasyamani, P. Shiv},
  journal   = {Cryst. Growth Des.},
  title     = {Top-Seeded Solution Crystal Growth and Functional Properties of Polar {LiFeP}$_2${O}$_7$},
  year      = {2012},
  issn      = {1528-7505},
  month     = Mar,
  number    = {4},
  pages     = {2127--2132},
  volume    = {12},
  doi       = {10.1021/cg3001587},
  publisher = {American Chemical Society (ACS)},
}

@Article{Wurm_2002,
  author    = {Wurm, Calin and Morcrette, Mathieu and Rousse, Gwenaelle and Dupont, Loïc and Masquelier, Christian},
  journal   = {Chem. Mater.},
  title     = {Lithium Insertion/Extraction into/from {LiMX}$_2${O}$_7$ Compositions ({M} = {Fe}, {V}; {X} = {P}, {As}) Prepared via a Solution Method},
  year      = {2002},
  issn      = {1520-5002},
  month     = May,
  number    = {6},
  pages     = {2701--2710},
  volume    = {14},
  doi       = {10.1021/cm020168e},
  publisher = {American Chemical Society (ACS)},
}

@Article{Apostolov_2021,
  author    = {Apostolov, A. T. and Apostolova, I. N. and Wesselinowa, J. M.},
  journal   = {Mod. Phys. Lett. B},
  title     = {{Magnetic and electric properties of multiferroic LiFeP$_2$O$_7$. Comparison with LiCrP$_2$O$_7$}},
  year      = {2021},
  issn      = {1793-6640},
  month     = Feb,
  number    = {09},
  pages     = {2150158},
  volume    = {35},
  doi       = {10.1142/S021798492150158X},
  publisher = {World Scientific Pub Co Pte Lt},
}

@Article{Guo_2023,
  author    = {Guo, Yaqian and Liu, Hui and Janson, Oleg and Fulga, Ion Cosma and van den Brink, Jeroen and Facio, Jorge I.},
  journal   = {Mater. Today Phys.},
  title     = {Spin-split collinear antiferromagnets: A large-scale ab-initio study},
  year      = {2023},
  issn      = {2542-5293},
  month     = Mar,
  pages     = {100991},
  volume    = {32},
  doi       = {10.1016/j.mtphys.2023.100991},
  publisher = {Elsevier BV},
}

@Article{Bai_2024,
  author    = {Bai, Ling and Feng, Wanxiang and Liu, Siyuan and \v{S}mejkal, Libor and Mokrousov, Yuriy and Yao, Yugui},
  journal   = {Adv. Funct. Mater.},
  title     = {Altermagnetism: Exploring New Frontiers in Magnetism and Spintronics},
  year      = {2024},
  issn      = {1616-3028},
  month     = "Sept",
  number    = {49},
  volume    = {34},
  pages = {2409327},
  doi       = {10.1002/adfm.202409327},
  publisher = {Wiley},
}

@Article{Zhang_2021,
  author    = {H. Zhang and C. D. Batista},
  journal   = {Phys. Rev. B},
  title     = {Classical spin dynamics based on {SU}(${N}$) coherent states},
  year      = {2021},
  month     = {sep},
  number    = {10},
  pages     = {104409},
  volume    = {104},
  doi       = {10.1103/PhysRevB.104.104409},
  publisher = {American Physical Society ({APS})},
}

@misc{SI,
  note = "See Supplemental Material at [URL to be provided by publisher] for details regarding the instability of the $\mathbf{q} = 0$ state in the $J_1\text{--}J_2\text{--}J_3$ model, the quality of the interaction parameter fit, DFT calculations, possible sources of additional anisotropy, and the effect of altermagnetic excahnge. Supplemental Material contains Refs.~\cite{PhysRevB.86.094414, Whangbo_2004,Dzyaloshinsky1958,Moriya1960,PhysRevLett.126.187201,Bai_2024, Guo_2023, PhysRevB.111.L060405,Zhang_2021,vasp_v1,PBE_v2,Usoft_v3,openmoclas,AnoRCC,aniso}"
}

@Article{Bih_2009,
  author    = {Bih, Hssain and Saadoune, Ismael and Ehrenberg, Helmut and Fuess, Hartmut},
  journal   = {J. Solid State Chem.},
  title     = {{Crystal structure, magnetic and infrared spectroscopy studies of the LiCr$_y$Fe$_{1-y}$P$_2$O$_7$ solid solution}},
  year      = {2009},
  issn      = {0022-4596},
  month     = Apr,
  number    = {4},
  pages     = {821--826},
  volume    = {182},
  doi       = {10.1016/j.jssc.2009.01.005},
  publisher = {Elsevier BV},
}

@Article{SALAH_2005,
  author    = {Ait Salah, A and Jozwiak, P and Garbarczyk, J and Benkhouja, K and Zaghib, K and Gendron, F and Julien, C},
  journal   = {J. Power Sources},
  title     = {{Local structure and redox energies of lithium phosphates with olivine- and Nasicon-like structures}},
  year      = {2005},
  issn      = {0378-7753},
  month     = Feb,
  number    = {2},
  pages     = {370--375},
  volume    = {140},
  doi       = {10.1016/j.jpowsour.2004.08.029},
  publisher = {Elsevier BV},
}

@article{Ollivier2011,
  author  = "Ollivier, Jacques and Mutka, Hannu",
  title   = "{IN5} Cold Neutron Time-of-Flight Spectrometer, Prepared to Tackle Single Crystal Spectroscopy",
  journal = "J. Phys. Soc. Jpn.",
  volume  = 80,
  number  = "Suppl.B",
  pages   = "SB003",
  year    = 2011,
  doi     = "10.1143/JPSJS.80SB.SB003"
}

@misc{4-01-1956,
  author  = "Peets, Darren C. and Andriushin, Nikita D. and Inosov, Dmytro S. and Ollivier, Jacques",
  title   = "Mapping out spin-wave excitations in the altermagnet {LiFeP}$_\text{2}${O}$_\text{7}$",
  doi     = "10.5291/ILL-DATA.4-01-1956",
  year    = 2026,
  publisher = "Institut Laue-Langevin (ILL)",
  note      = "{I}nstitut Laue-Langevin (ILL), doi:\href{https://doi.org/10.5291/ILL-DATA.4-01-1956}{10.5291/ILL-DATA.4-01-1956}"
}

@article{g6dt-rf8c,
  title = {Altermagnetic and Dipolar Splitting of Magnons in {FeF}$_{2}$},
  author = {Sears, J. and Garlea, V. O. and Lederman, D. and Tranquada, J. M. and Zaliznyak, I. A.},
  journal = {Phys.\ Rev.\ Lett.},
  volume = {136},
  issue = {22},
  pages = {226701},
  numpages = {7},
  year = {2026},
  month = {Jun},
  publisher = {American Physical Society},
  doi = {10.1103/g6dt-rf8c},
  url = {https://link.aps.org/doi/10.1103/g6dt-rf8c}
}

@article{PhysRevB.111.L060405,
  title = {Observing altermagnetism using polarized neutrons},
  author = {McClarty, Paul A. and Gukasov, Arsen and Rau, Jeffrey G.},
  journal = {Phys. Rev. B},
  volume = {111},
  issue = {6},
  pages = {L060405},
  numpages = {7},
  year = {2025},
  month = {Feb},
  publisher = {American Physical Society},
  doi = {10.1103/PhysRevB.111.L060405},
  url = {https://link.aps.org/doi/10.1103/PhysRevB.111.L060405}
}

@article{Dzyaloshinsky1958,
  title   = "A thermodynamic theory of ``weak'' ferromagnetism of antiferromagnetics",
  journal = "J.\ Phys.\ Chem.\ Solids",
  volume  = 4,
  number  = 4,
  pages   = "241--255",
  year    = 1958,
  issn    = "0022-3697",
  doi     = "10.1016/0022-3697(58)90076-3",
  author  = "I. Dzyaloshinsky"
}

@article{Moriya1960,
  title   = "Anisotropic Superexchange Interaction and Weak Ferromagnetism",
  author  = "Moriya, T{\^o}ru",
  journal = "Phys.\ Rev.",
  volume  = 120,
  issue   = 1,
  pages   = "91--98",
  year    = 1960,
  month   = "Oct",
  publisher = "American Physical Society",
  doi     = "10.1103/PhysRev.120.91"
}

@article{PhysRevLett.126.187201,
  title = {Room-Temperature Antiferromagnetic Resonance and Inverse Spin-{H}all Voltage in Canted Antiferromagnets},
  author = {Boventer, I. and Simensen, H. T. and Anane, A. and Kl{\"a}ui, M. and Brataas, A. and Lebrun, R.},
  journal = {Phys. Rev. Lett.},
  volume = {126},
  issue = {18},
  pages = {187201},
  numpages = {7},
  year = {2021},
  month = {May},
  publisher = {American Physical Society},
  doi = {10.1103/PhysRevLett.126.187201},
  url = {https://link.aps.org/doi/10.1103/PhysRevLett.126.187201}
}

@misc{OPARA1639,
  author   = "N. D. Andriushin and S. M. Avdoshenko and J. Ollivier and Y. Kuk and P. S. Halasyamani and D. C. Peets and D. S. Inosov",
  title    = "Data Underpinning: Magnetic interactions and spin-flop transition in {LiFeP}$_\text{2}${O}$_\text{7}$",
  doi     = "10.25532/OPARA-1639",
  year    = 2026,
  publisher = "Technische Universit{\"a}t Dresden",
  note    = "{OPARA} repository, Technische Universit{\"a}t Dresden, doi:\href{https://doi.org/10.25532/OPARA-1639}{10.25532/OPARA-1639}"
}

@article{vasp_v1,
title = {Ab initio molecular dynamics for liquid metals},
author = {Kresse, G. and Hafner, J.},
journal = {Phys. Rev. B},
volume = {47},
issue = {1},
pages = {558(R)--561(R)},
numpages = {0},
year = {1993},
month = {Jan},
publisher = {American Physical Society},
doi = {10.1103/PhysRevB.47.558},
url = {https://link.aps.org/doi/10.1103/PhysRevB.47.558}
}

@article{PBE_v2,
author = {Perdew, John P. and Ernzerhof, Matthias and Burke, Kieron},
title = {Rationale for mixing exact exchange with density functional approximations},
journal = {J. Chem. Phys.},
volume = {105},
number = {22},
pages = {9982-9985},
year = {1996},
month = {12},
issn = {0021-9606},
doi = {10.1063/1.472933},
url = {https://doi.org/10.1063/1.472933},
}

@article{Usoft_v3,
title = {From ultrasoft pseudopotentials to the projector augmented-wave method},
author = {Kresse, G. and Joubert, D.},
journal = {Phys. Rev. B},
volume = {59},
issue = {3},
pages = {1758--1775},
numpages = {0},
year = {1999},
month = {Jan},
publisher = {American Physical Society},
doi = {10.1103/PhysRevB.59.1758},
url = {https://link.aps.org/doi/10.1103/PhysRevB.59.1758}
}

@article{AnoRCC,
author = {Roos, Bj{\"o}rn O. and Lindh, Roland and Malmqvist, Per-{\AA}ke and Veryazov, Valera and Widmark, Per-Olof and Borin, Antonio Carlos},
title = {{New Relativistic Atomic Natural Orbital Basis Sets for Lanthanide Atoms with Applications to the Ce Diatom and LuF$_3$}},
journal = {J. Phys. Chem. A},
volume = {112},
number = {45},
pages = {11431-11435},
year = {2008},
month = {11},
issn = {1089-5639},
doi = {10.1021/jp803213j},
url = {https://doi.org/10.1021/jp803213j},
}

@article{openmoclas,
author = {Aquilante, Francesco and Autschbach, Jochen and Baiardi, Alberto and Battaglia, Stefano and Borin, Veniamin A. and Chibotaru, Liviu F. and Conti, Irene and De Vico, Luca and Delcey, Micka{\"e}l and {Fdez. Galv{\'a}n}, Ignacio and Ferr{\'e}, Nicolas and Freitag, Leon and Garavelli, Marco and Gong, Xuejun and Knecht, Stefan and Larsson, Ernst D. and Lindh, Roland and Lundberg, Marcus and Malmqvist, Per {\AA}ke and Nenov, Artur and Norell, Jesper and Odelius, Michael and Olivucci, Massimo and Pedersen, Thomas B. and {Pedraza-Gonz{\'a}lez}, Laura and Phung, Quan M. and Pierloot, Kristine and Reiher, Markus and Schapiro, Igor and {Segarra-Mart{\'\i}}, Javier and Segatta, Francesco and Seijo, Luis and Sen, Saumik and Sergentu, Dumitru-Claudiu and Stein, Christopher J. and Ungur, Liviu and Vacher, Morgane and Valentini, Alessio and Veryazov, Valera},
title = {{Modern quantum chemistry with [Open]Molcas}},
journal = {J. Chem. Phys.},
volume = {152},
number = {21},
pages = {214117},
year = {2020},
month = {06},
issn = {0021-9606},
doi = {10.1063/5.0004835},
url = {https://doi.org/10.1063/5.0004835},
}

@article{aniso,
author = {Chibotaru, L. F. and Ungur, L.},
title = {{Ab initio calculation of anisotropic magnetic properties of complexes. I. Unique definition of pseudospin Hamiltonians and their derivation}},
journal = {J. Chem. Phys.},
volume = {137},
number = {6},
pages = {064112},
year = {2012},
month = {08},
issn = {0021-9606},
doi = {10.1063/1.4739763},
url = {https://doi.org/10.1063/1.4739763},
}

@article{PhysRevB.101.224419,
  title = {Nonreciprocal magnons due to symmetric anisotropic exchange interaction in honeycomb antiferromagnets},
  author = {Matsumoto, Takuya and Hayami, Satoru},
  journal = {Phys. Rev. B},
  volume = {101},
  issue = {22},
  pages = {224419},
  numpages = {7},
  year = {2020},
  month = {Jun},
  publisher = {American Physical Society},
  doi = {10.1103/PhysRevB.101.224419},
  url = {https://link.aps.org/doi/10.1103/PhysRevB.101.224419}
}

@article{PhysRevLett.119.047201,
  title = {{Nonreciprocal Magnons and Symmetry-Breaking in the Noncentrosymmetric Antiferromagnet}},
  author = {Gitgeatpong, G. and Zhao, Y. and Piyawongwatthana, P. and Qiu, Y. and Harriger, L. W. and Butch, N. P. and Sato, T. J. and Matan, K.},
  journal = {Phys. Rev. Lett.},
  volume = {119},
  issue = {4},
  pages = {047201},
  numpages = {5},
  year = {2017},
  month = {Jul},
  publisher = {American Physical Society},
  doi = {10.1103/PhysRevLett.119.047201},
  url = {https://link.aps.org/doi/10.1103/PhysRevLett.119.047201}
}

@Article{Sato_2019,
  author    = {Sato, Taku J and Matan, Kittiwit},
  journal   = {J. Phys. Soc. Jpn.},
  title     = {{Nonreciprocal Magnons in Noncentrosymmetric Magnets}},
  year      = {2019},
  issn      = {1347-4073},
  month     = Aug,
  number    = {8},
  pages     = {081007},
  volume    = {88},
  doi       = {10.7566/JPSJ.88.081007},
  publisher = {Physical Society of Japan},
}

@article{Dahlbom2025,
doi = {10.21105/joss.08138},
url = {https://doi.org/10.21105/joss.08138},
year = {2025},
publisher = {The Open Journal},
volume = {10}, number = {116}, pages = {8138},
author = {Dahlbom, David and Zhang, Hao and Miles, Cole and Quinn, Sam and Niraula, Alin and Thipe, Bhushan and Wilson, Matthew and Matin, Sakib and Mankad, Het and Hahn, Steven and Pajerowski, Daniel and Johnston, Steve and Wang, Zhentao and Lane, Harry and Li, Ying Wai and Bai, Xiaojian and Mourigal, Martin and Batista, Cristian D. and Barros, Kipton},
title = {Sunny.jl: A Julia Package for Spin Dynamics},
journal = {JOSS} }

\smallskip
\noindent\textbf{Data availability}
The data that support the findings of this article are openly available\,\cite{4-01-1956,OPARA1639}.

\noindent\textbf{Competing interests}
The authors declare no competing interests.

\noindent\textbf{Acknowledgments}
We thank S. Nikitin for stimulating discussions. We acknowledge financial support from the German Research Foundation (DFG) through project C03 of the Collaborative Research Center SFB 1143 (project No.\ 247310070); and through the W\"urzburg-Dresden Cluster of Excellence on Complexity and Topology in Quantum Matter\,---\,\textit{ct.qmat} (EXC~2147, Project No.\ 390858490). PSH and YK thank the Welch Foundation (grant No.\ E-1457) for support. \smallskip

\vfill
\onecolumngrid\clearpage
\renewcommand{\thefigure}{S\arabic{figure}}
\renewcommand{\thetable}{S\arabic{table}}
\renewcommand\theequation{S\arabic{equation}}
\renewcommand\thesection{S\arabic{section}}

\centerline{\large{\bf {Supplemental Material to accompany the article}}} 

\vskip1mm

\centerline{\large{\bf {``Magnetic interactions and spin-flop transition in LiFeP$_2$O$_7$''}}}

\vskip4mm

\centerline{N.~D.\ Andriushin, S.~M.\ Avdoshenko, J.\ Ollivier, Y. Kuk, P.~S.\  Halasyamani, D.~C.\ Peets, and D.~S.\ Inosov}

\centerline{ } 

\vskip10mm
\twocolumngrid

\section{Instability of the {\bfseries\MakeLowercase{q}}\,=\,0 state in the {\slshape J}$_\text{1}$--{\slshape J}$_\text{2}$--{\slshape J}$_\text{3}$ model}

\begin{figure}[b]
  \includegraphics[width=\columnwidth]{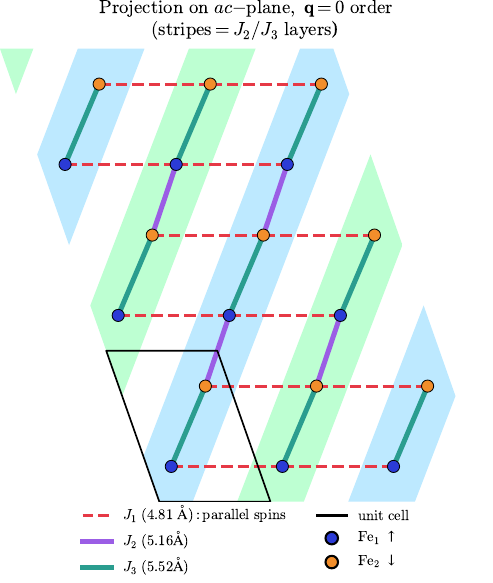}
  \caption{~Exchange network in the $J_1$--$J_2$--$J_3$ model. Projection of the Fe network on the $ac$ plane for the $\mathbf q=0$ order; the black parallelogram is one unit cell. The $J_2$ (purple) and $J_3$ (green) bonds form layers (blue and green stripes) connected only by $J_1$ (dashed red) along $\mathbf a$, where spins are parallel.}
  \label{FigS1}
\end{figure}

Restricting the exchange network to $J_1$ ($4.81$~\AA), $J_2$ ($5.16$~\AA) and $J_3$ ($5.52$~\AA) ($J_4=J_5=0$), the Fe1--Fe2 couplings $J_2$ and $J_3$ connect each Fe only to Fe of the other sublattice whose cell indices differ by multiples of $(1\,0\,1)$. They therefore form decoupled layers spanned by $\mathbf b$ and $\mathbf a + \mathbf c$ (Fig.~\ref{FigS1}), which are linked only by the intrasublattice coupling $J_1$ along $\mathbf a$. We consider only antiferromagnetic couplings $J_i > 0$, as is appropriate for Fe--O$\,\cdots\,$O--Fe super-superexchange paths and consistent with the nearly antiparallel Fe1/Fe2 order and with all values obtained from the spin-wave dispersion fitting. In the observed $\mathbf q=0$ structure every $J_2$ and $J_3$ bond is satisfied, but every $J_1$ bond connects parallel spins. Since $J_2$ and $J_3$ do not depend on the relative orientation of neighboring layers, reversing alternate layers costs nothing in these couplings and gains the full $J_1$ energy.

For a classical Heisenberg model the energy of a single-$\mathbf q$ state is determined by the lowest eigenvalue of the Fourier transform of the exchange matrix, and the classical ground state is the wave vector $\mathbf q$ that minimizes it. Writing $\mathbf q=(H\,K\,L)$ in reciprocal lattice units, the Fourier transforms of the Fe1--Fe1 (equal to Fe2--Fe2) and Fe1--Fe2 couplings are
\begin{align}
  J_{AA}(\mathbf q) &= J_{BB}(\mathbf q) = 2J_1\cos 2\pi H, \\
  J_{AB}(\mathbf q) &= \bigl(1+e^{-2\pi i K}\bigr)\bigl[\,J_3 + J_2\,e^{-2\pi i (H+L)}\bigr],
\end{align}
where the factor $(1+e^{-2\pi iK})$ comes from the two symmetry-equivalent bonds related by the $2_1$ screw axis. The exchange matrix is
\begin{equation}
  \mathcal J(\mathbf q)=\begin{pmatrix} J_{AA} & J_{AB}\\ J_{AB}^{*} & J_{BB}\end{pmatrix},
\end{equation}
with eigenvalues $J_{AA}(\mathbf q)\pm\lvert J_{AB}(\mathbf q)\rvert$. The lowest one is

\begin{equation}
  \lambda_{\min}(\mathbf q) = 2J_1\cos 2\pi H
  - 2\,\lvert\cos\pi K\rvert\,\bigl\lvert J_3 + J_2\,e^{-2\pi i (H+L)}\bigr\rvert .
\end{equation}

For $J_i>0$ the lowest eigenvalue is bounded from below by $\lambda_{\min}\ge -2J_1-2(J_2+J_3)$. The bound is reached only if $\cos 2\pi H=-1$, $\lvert\cos\pi K\rvert=1$ and $H+L\in\mathbb Z$, i.e.\ at $\mathbf q=(\tfrac12\,0\,\tfrac12)$, which is therefore the unique minimum. The $\mathbf q=0$ state lies higher by $\lambda_{\min}(\Gamma)-\lambda_{\min}(\tfrac12\,0\,\tfrac12)=4J_1>0$. Hence the $\mathbf q=0$ order observed experimentally is never the classical ground state of the $J_1$--$J_2$--$J_3$ model, for any choice of antiferromagnetic couplings. Including the couplings $J_4$ and $J_5$ (Fe1--Fe2 bonds shifted by one lattice vector along $\mathbf a$ and along $\mathbf c$) makes the Fe1--Fe2 coupling depend on $H-L$ as well, and stabilizes $\mathbf q=0$ roughly when $J_4+J_5>J_1$; for the fitted values ($J_4+J_5=0.38$~meV, $J_1=0.062$~meV), $\mathbf q=0$ is the global minimum.

\section{Fit of magnetic interactions} \label{app:INSfit}

\begin{figure*}[t]
  \includegraphics[width=\textwidth]{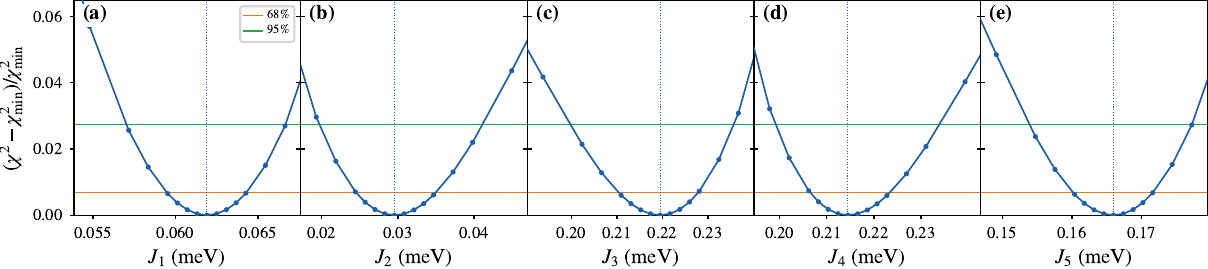}
	\caption{~Relative change of $\chi^2$ under variation of individual fit parameters. The orange and green horizontal lines show the 68.3\% and 95.4\% confidence thresholds, respectively.}
	\label{FigS2}
\end{figure*}

The magnetic interactions in \life\ were modeled with five antiferromagnetic, isotropic exchange interactions and dipole--dipole interaction, as described in the main text. The interaction parameters were obtained by fitting the linear spin-wave dispersion calculated with the \textsc{Sunny} package~\cite{Zhang_2021} to the experimental spin-wave dispersion. To demonstrate the quality of the fit, this section provides additional details on the robustness of the solution.

The solution is stable with respect to variations of the individual parameters (Fig.~\ref{FigS2}). For each of the five parameters, the relative residual $(\chi^2-\chi^2_\mathrm{min})/\chi^2_\mathrm{min}$ has a well-defined minimum as the parameter is varied. The uncertainties were estimated from the relative change of $\chi^2$, using thresholds of $1/(N-M)$ and $4/(N-M)$ for the 68.3\% ($1\sigma$) and 95.4\% ($2\sigma$) confidence levels, respectively, where $N = 151$ is the number of reference points and $M = 5$ is the number of fitted parameters.

\begin{figure}
  \includegraphics[width=\columnwidth]{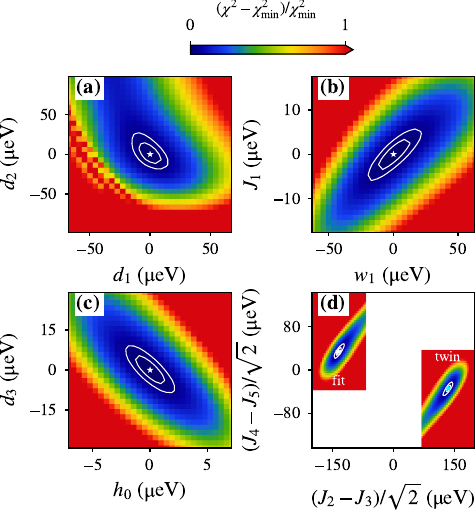}
    \caption{~Residual maps $(\chi^2 - \chi^2_\mathrm{min})/\chi^2_\mathrm{min}$ in selected planes of parameter space: (a)~$\mathbf{d}_1$--$\mathbf{d}_2$, (b)~$\mathbf{w}_1$--$J_1$, (c)~$\mathbf{h}_0$--$\mathbf{d}_3$, and (d)~the plane of $(J_2 - J_3)/\sqrt{2}$ and $(J_4 - J_5)/\sqrt{2}$ (vectors defined in the text). In (a)--(c) the coordinates are displacements from the solution of Table~I of the main text (white star). In (d) they are measured from the midpoint between the solution (white star) and its twin with $J_2 \leftrightarrow J_3$, $J_4 \leftrightarrow J_5$ (cyan star). Only windows around the two minima were calculated. White contours show the 68.3\% and 95.4\% confidence levels.}
	\label{FigS3}
\end{figure}

We also examined the residuals along directions in parameter space that involve several parameters at once. Although the solution is a stable minimum with respect to each individual parameter, correlations between parameters could still undermine the robustness of the fit. We therefore calculated residual maps in selected planes of parameter space, shown in Fig.~\ref{FigS3}. The axes of the parameter space are ordered as $[J_1, J_2, J_3, J_4, J_5]$. 

The vectors that change several exchange constants simultaneously are $\mathbf{d}_1 = [0, 1, 1, \overline{1}, \overline{1}]/2$, $\mathbf{d}_2 = [0, 1, \overline{1}, 1, \overline{1}]/2$, $\mathbf{d}_3 = [0, 1, \overline{1}, \overline{1}, 1]/2$, and $\mathbf{h}_0 = [0, 1, 1, 1, 1]/2$; $\mathbf{h}_0$ scales $J_2$--$J_5$ together. The vector $\mathbf{w}_1 = [0, 0.37, \overline{0.29}, 0.69, \overline{0.55}]$ is the combination of $J_2$--$J_5$ most strongly correlated with $J_1$, obtained from the covariance matrix of the fit.

Panels (a)--(c) show the planes $\mathbf{d}_1$--$\mathbf{d}_2$, which contains the two softest directions of $\chi^2$, $\mathbf{w}_1$--$J_1$, and $\mathbf{h}_0$--$\mathbf{d}_3$. Some correlations are present, most visibly between $J_1$ and $\mathbf{w}_1$, but they are moderate, and the solution lies in a well-defined valley without additional minima.

\begin{figure}
  \includegraphics[width=\columnwidth]{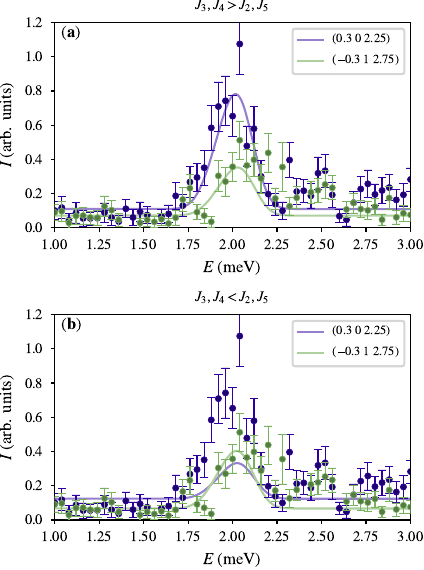}
	\caption{~The INS intensity at two scattering vectors $\mathbf{q}_1 = (0.3, 0, 2.25)$ and $\mathbf{q}_2 = (-0.3, 1, 2.75)$. Panel (a) shows a comparison with the model presented in Table~I of the main text with $J_3$ and $J_4$ being the strongest interactions. Panel (b) shows a comparison with an alternative model obtained from the original set through interchanging the exchange parameters $J_2 \leftrightarrow J_3$ and $J_4 \leftrightarrow J_5$.}
	\label{FigS4}
\end{figure}

The fitted parameters reproduce the observed dispersions well. However, the model has a property that must be addressed: interchanging the exchange parameters $J_2 \leftrightarrow J_3$ and $J_4 \leftrightarrow J_5$ (applied together) yields exactly the same dispersion as the original parameter set. This second minimum is visible in Fig.~\ref{FigS3}(d). The dispersions alone therefore cannot discriminate between the two solutions. The INS intensities, however, differ between them, especially at certain low-symmetry $\mathbf{q}$ points, which allows the ambiguity to be resolved. Comparing the simulated intensities with the experimental data, we conclude that the solution given in Table~I of the main text is the correct one (see Fig.~\ref{FigS4}). At the two scattering vectors $\mathbf{q}_1 = (0.3, 0, 2.25)$ and $\mathbf{q}_2 = (-0.3, 1, 2.75)$, the magnon band has an energy of $\sim\!1.9$~meV and an intensity ratio of $I_1/I_2 \approx 2.5$. The parameter set in Table~I of the main text reproduces this ratio, whereas the interchanged (twin) solution has the same dispersion but predicts an inverted intensity ratio $I_1/I_2 \approx 0.6$. Our assignment is further supported by the spin-dimer analysis, which also identifies $J_3$ and $J_4$ as the strongest interactions~\cite{Whangbo_2004}.

\begin{figure}
  \includegraphics[width=\columnwidth]{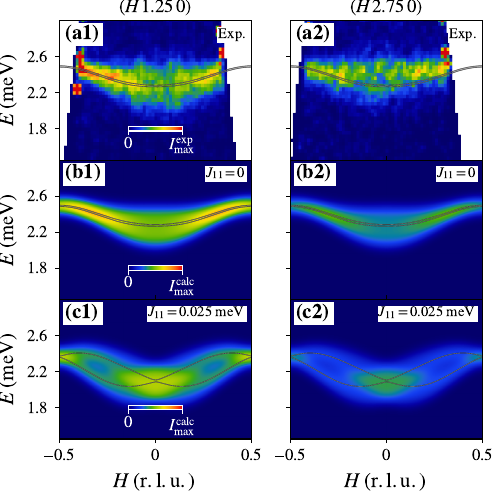}
	\caption{~INS spectra along $(H\,1.25\,0)$ (left) and $(H\,2.75\,0)$ (right). (a1,a2)~Experiment at 1.5~K. (b1,b2)~LSWT calculation for the best-fit model of Table~I. (c1,c2)~The same model with an additional coupling $J_{11} = 0.025$~meV. Lines show the magnon dispersions of both domains: for $J_{11} = 0$ in (a,b) and for $J_{11} = 0.025$~meV in (c).}
	\label{FigS5}
\end{figure}

\section{Effect of altermagnetic exchange}

In altermagnets, a chiral magnon splitting arises intrinsically, without any external field~\cite{Bai_2024, Guo_2023, PhysRevB.111.L060405}. Theoretical studies have proposed \life\ as an altermagnet candidate, so such a splitting is possible in principle. It is allowed by symmetry because the two magnetic sublattices are related only by the $2_1$ screw axis, and not by a translation or an inversion.

The shortest-range exchange interactions that can produce a chiral splitting are not included in our model. They form a pair of couplings, $J_{11}$ and $J^{\prime}_{11}$, with the same bond length of 9.38~\AA\ and coordination number 2, both connecting a sublattice to itself. For Fe1 they correspond to the unit-cell offsets $[1,1,0]$ and $[-1,1,0]$, respectively; the $2_1$ screw axis maps them onto the offsets $[-1,1,0]$ and $[1,1,0]$ of Fe2. The two bonds are therefore interchanged between the sublattices, and only the difference $J_{11} - J^{\prime}_{11}$ produces a splitting. The splitting vanishes for integer and half-integer $H$ or $K$ and is maximal for $H, K = n \pm 1/4$, e.g., at $(0.25, 0.25, 0)$ and $(0.75, 0.75, 0)$. For a test, we set $J_{11} = 0.025$~meV and $J^{\prime}_{11} = 0$, which gives a maximal splitting of $\sim\!0.25$~meV. The effect can be seen in Fig.~\ref{FigS5}(b1--c2) by comparing the models with and without $J_{11}$. A small splitting visible in Fig.~\ref{FigS5}(b1,b2) originates from the dipole--dipole interaction and is not chiral.

The chiral splitting was not detected in our experiment [Fig.~\ref{FigS5}(a1,a2)]. The energy--momentum cuts show a weak broadening of the magnon mode at $(0, 2.75, 0)$ and $(0, 1.25, 0)$. This broadening is unrelated to altermagnetism, since the chiral splitting vanishes for $H = 0$. Instead, it stems from the finite integration range in the orthogonal reciprocal-space directions, along which the dispersion is steep, and it is reproduced by our simulation without altermagnetic exchange. In the regions where a chiral splitting is expected, $(\pm0.25, 2.75, 0)$ and $(\pm0.25, 1.25, 0)$, no additional features are observed.

\section{First-principles calculations} \label{sec:DFT}

In agreement with previous reports~\cite{Guo_2023,Bai_2024}, our density functional theory (DFT) calculations predict a collinear antiferromagnetic ground state, with opposite spin polarization of the Fe $3d$ states on the two sublattices, as seen in the Fe-projected densities of states.

\begin{figure*}[t] 
\centering
\includegraphics[width=\textwidth]{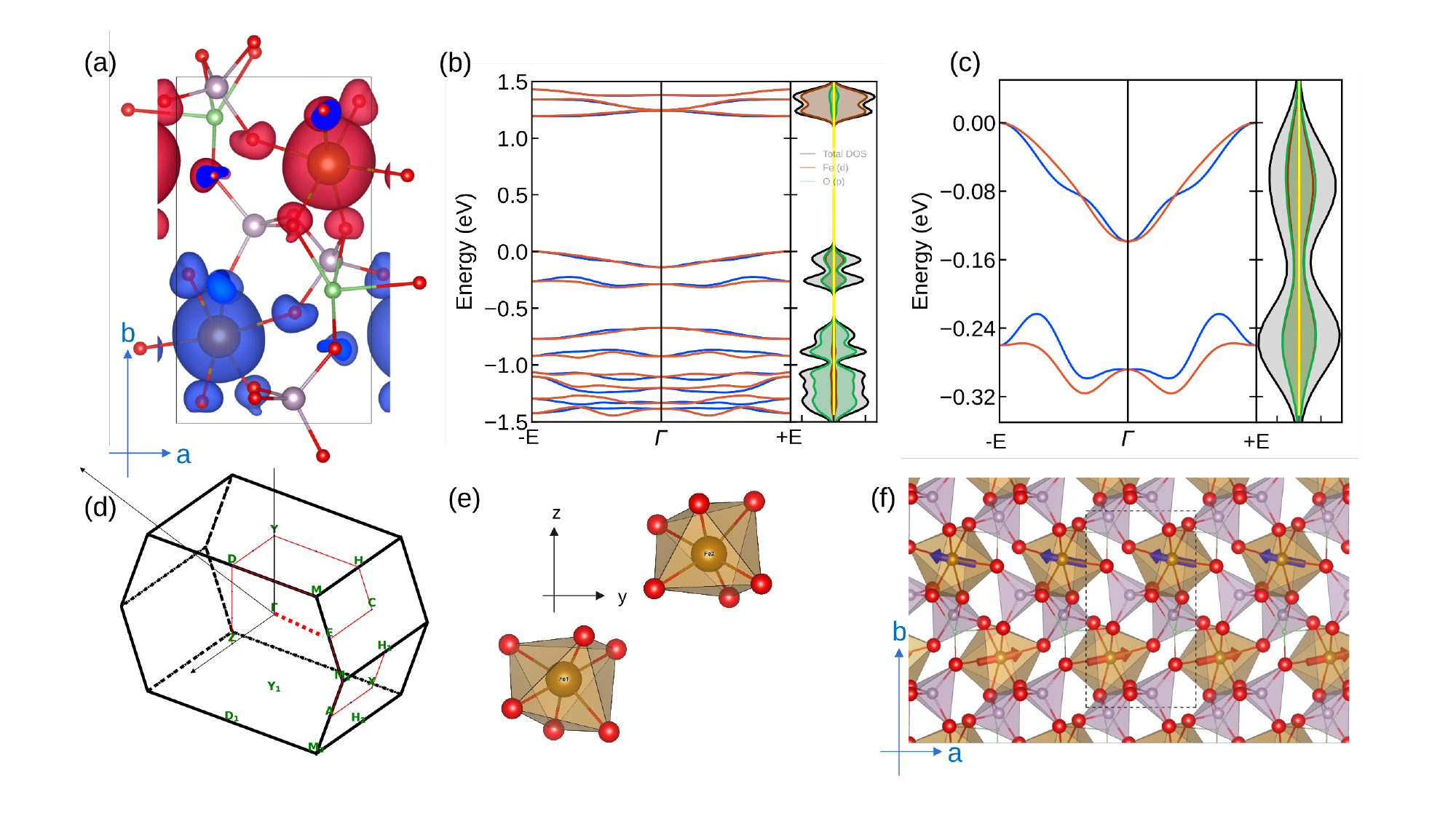}
\caption{Electronic structure and local magnetic geometry of LiFeP$_2$O$_7$. (a)~Spin-density isosurface at $0.05~\mathrm{e}/\text{\AA}^{3}$ obtained from density-functional theory (DFT) with the PBE functional and the projector-augmented-wave (PAW) method, showing antiparallel Fe spin densities (red/blue) inside the cell with lattice vectors $\mathbf{a}$ and $\mathbf{b}$ indicated. (b)~Band energies along the E--$\Gamma$--E section together with the total and Fe($d$)/O($p$) partial DOS computed on a $12\times12\times12$ $\mathbf{k}$ grid; red and blue lines denote the two spin channels. (c)~Enlarged view of the band dispersion near the Fermi level ($E_{\mathrm{F}} = 0$), highlighting the spin-up/spin-down splitting that signals the altermagnetic character of the bands; the corresponding spin-resolved DOS is shown in the right-hand panel. (d)~Brillouin zone of LiFeP$_2$O$_7$ with the $\Gamma$--E path used in (b) and (c) marked by the red dotted line. (e)~FeO$_6$ polyhedral cluster employed in the RAS/RASSI/SO model, shown in the crystal-relative orientation and in the laboratory frame ($x$, $y$, $z$). (f)~Ground-state spin configuration projected onto the structure, the local Fe moments lying predominantly in the $\mathbf{ab}$ plane.}
\label{FigS6}
\end{figure*}

The structure of \life\ was examined at the PBE level using the projector-augmented-wave (PAW) method as implemented in \textsc{Vasp} (v6)~\cite{vasp_v1,PBE_v2,Usoft_v3}, with standard PAW potentials and a $6\times6\times6$ $\Gamma$-centered $\mathbf{k}$-point grid. The experimental structure was confirmed to be of high quality: the geometry optimization converged in a single step, without any structural adjustment. The electronic structure was then reevaluated on a dense $12\times12\times12$ $\mathbf{k}$-point grid; the resulting spin density, band structure, and total density of states are summarized in Fig.~\ref{FigS6}.

First-principles complete active space self-consistent field (CASSCF) calculations were performed for the FeO$_6$ cluster (Fe$^{3+}$ in the field of O point charges derived from the DFT charge densities) at the DKH2/RAS/RASSI-SO/VDZ-RCC model-system level of theory using \textsc{OpenMolcas}~\cite{openmoclas,AnoRCC}. The ground-state $3d^5$ configuration has $S=5/2$; its single configuration state function (CSF) root was mixed with all 24 CSF roots of the $S=3/2$ manifold. After solving the spin-free CAS problem, all 25 roots were included in a state-interaction treatment with the spin-orbit coupling (SOC) Hamiltonian. For each doubly degenerate SOC state, the $g$ tensor was computed by first-order perturbation theory. The decomposition of the SOC states into the $S=1/2$ pseudospin multiplet and the \textit{ab initio} crystal-field (CEF) splitting scheme were obtained using the \texttt{SINGLE\_ANISO} module \cite{aniso}. At second order in perturbation theory, we find a very small local anisotropy, $D = 0.035~\mathrm{cm}^{-1}$, i.e., the single-ion anisotropy is negligible. Its easy axis, $[0.09, 0.98, 0.19]$ in the frame $x \parallel a$, $y \parallel b$, $z \parallel c^*$, lies within $\sim\!12^\circ$ of the $b$ axis rather than along the ordered-moment direction $a$.

\section{Anisotropy beyond dipole--dipole interactions}

The interaction model presented in the main text is a minimal model capable of capturing the spin-wave dispersion, predominant spin orientation and spin-flop transition. However, the predicted spin-flop field is $\sim\!20\%$ lower than that observed in the experiment. Additionally, the observed energy (centroid of the peak) at the $\Gamma$ points is also consistently higher than simulated. For instance, for $q = (0\,1\,0)$ the experimental energy is $E_\mathrm{obs} = 0.714(2)$~meV and the simulated value is $E_\mathrm{sim} = 0.608$~meV. The center of the Brillouin zone is the only weak point of the model, and this clearly indicates that an additional source of anisotropy beyond dipole--dipole interactions is present in \life.

Anisotropy arising from spin--orbit coupling is expected to be small due to the quenched orbital moment of the high-spin Fe$^{3+}$; however, it is still plausible as it might be finite in a low-symmetry crystal environment. Such a contribution from single-ion anisotropy could raise the dispersion at the $\Gamma$ points and increase the spin-flop field slightly. The scale of single-ion anisotropy estimated from CASSCF calculations is very small ($D = 0.035~\mathrm{cm}^{-1}\approx0.0043~\mathrm{meV}$) and its easy axis lies close to $b$ rather than $a$, so it would, if anything, slightly lower the spin gap. We therefore consider single-ion anisotropy an unlikely origin of the discrepancy.

Another plausible ingredient which could be added to the minimal model is the Dzyaloshinskii--Moriya interaction (DMI), which is allowed in \life.  A tiny ferromagnetic canting, which was experimentally observed in magnetization measurements~\cite{PhysRevB.86.094414}, indirectly hints that a finite DMI could be present. The DMI contributes to the zone-center gap, but its contribution is fixed by the measured canting. In a weakly canted antiferromagnet, the canting angle is $\theta = H_\mathrm{D}/2H_\mathrm{E}$~\cite{Dzyaloshinsky1958,Moriya1960}, where $H_\mathrm{E}$ and $H_\mathrm{D}$ are the exchange and Dzyaloshinskii fields. The measured moment of $0.024\,\mu_\mathrm{B}$ per Fe gives $\theta \approx 4.8\times10^{-3}$ radians, and with $g\mu_\mathrm{B}H_\mathrm{E} = 2S(J_2+J_3+J_4+J_5) \approx 3.2$~meV we obtain $g\mu_\mathrm{B}H_\mathrm{D} \approx 0.03$~meV ($\mu_0 H_\mathrm{D} \approx 0.26$~T), independent of how the DMI is distributed among the bonds. At zero field, the DMI raises the gap of the mode in which the moments tilt towards the DM vector according to $\Delta^2 = \Delta_0^2 + (g\mu_\mathrm{B}H_\mathrm{D})^2$~\cite{PhysRevLett.126.187201}, i.e., by less than 1~$\mu$eV, which is negligible compared to the observed discrepancy of $\sim\!0.1$~meV. The DMI can therefore account for the ferromagnetic canting but not for the enhanced spin gap.

\end{document}